\documentclass[11pt]{article}

\usepackage[T1]{fontenc}
\usepackage{amsmath,amsthm}
\usepackage{newtxtext,newtxmath}
\usepackage[margin=1in]{geometry}
\usepackage{enumitem}
\usepackage{pgfplots}
\pgfplotsset{compat=1.18}
\usepackage[hidelinks]{hyperref}

\setlist{itemsep=2pt,topsep=2pt,parsep=0pt}

\newtheorem{theorem}{Theorem}[section]
\newtheorem{lemma}[theorem]{Lemma}
\newtheorem{proposition}[theorem]{Proposition}
\newtheorem{corollary}[theorem]{Corollary}
\theoremstyle{definition}
\newtheorem{definition}[theorem]{Definition}
\newtheorem{example}[theorem]{Example}
\newtheorem{remark}[theorem]{Remark}

\newcommand{\R}{\mathbb{R}}
\newcommand{\Q}{\mathbb{Q}}
\newcommand{\Z}{\mathbb{Z}}

\newcommand{\rank}{\operatorname{rank}}
\newcommand{\spn}{\operatorname{span}}
\newcommand{\diag}{\operatorname{diag}}
\newcommand{\xb}{\bar x}

\pgfplotsset{
  zeroplane/.style={
    axis lines=middle, xtick=\empty, ytick=\empty,
    axis line style={-stealth, gray!70}, clip mode=individual,
    xlabel style={at={(ticklabel* cs:1)}, anchor=west, font=\small},
    ylabel style={at={(ticklabel* cs:1)}, anchor=south, font=\small}},
  zeroset/.style={thick, black},
  indist/.style={line width=2.2pt, gray!55},
}

\title{When can one identify \texorpdfstring{$r$}{r} parameters with
\texorpdfstring{$r+1$}{r+1} experiments in which the first \texorpdfstring{$r$}{r} are
predetermined?}
\author{Eduardo D. Sontag}
\date{December 2026}

\begin{document}
\maketitle

\begin{abstract}
Let $\beta(x,u)$ be a real-analytic response depending on a parameter $x\in\R^r$ and an input
$u\in\R^m$, normalized so that $\beta(0,\cdot)\equiv0$.
We proved in earlier work that, for a
generic set of $r+1$ inputs, the
vanishing of $\beta(x,\cdot)$ at those inputs forces
$\beta(x,\cdot)\equiv0$, and showed by counterexample that $r$ inputs do
not suffice in general. In applications, however, we might not have
control over the first $r$ inputs.
For example, $r$ experiments might already have been performed.
So it is interesting to ask whether just one additional, and generic,
input is enough to obtain such a distinguishing set.
In this note, we show that this is true provided that the Jacobian of the prescribed
measurements is invertible. The property is only needed at each parameter that they fail to distinguish from the base point
but that is nevertheless distinguishable from it. A generalized version of the condition allows for redundancy in
the parametrization. Very simple examples show that some hypothesis is
needed, in the sense that a single good
completion may exist while every other one fails, and that the set of good completions,
although residual and of full measure, need not be open.
\end{abstract}

\section{Introduction}

Suppose that we may perform experiments on a ``black box'' that is characterized by a vector
$x\in\R^r$ of unknown parameters.
Each such experiment is described by an ``input'' $u\in\R^m$ and returns a scalar measurement $\beta(x,u)$. How many experiments are
needed in order to determine the parameters?

Of course, two parameter vectors $x$ and $x'$ that produce the same response to every input,
$\beta(x,\cdot)\equiv\beta(x',\cdot)$, can never be told apart by any experiment; they are
``indistinguishable''. So the question is how many inputs are needed in order to distinguish
every pair of parameters that can be distinguished at all. For real-analytic responses, it turns
out that $2r+1$ inputs always suffice, and in fact a generic set of $2r+1$ inputs does the job
\cite{S96,S02}. This bound is best possible in general \cite[\S3.2]{S02}.

A less demanding question, which arises for instance when one only wishes to decide whether a
certain term appears in a model at all \cite[\S6.10]{S02}, is that of distinguishing a single
``base'' parameter $x_0$ from every parameter that is distinguishable from it. For this
``pointed'' problem, a generic set of $r+1$ inputs suffices \cite[Theorem~1]{S96},
\cite[\S6.10]{S02}, and a very simple example (Example~\ref{ex:sine}) shows that $r$ inputs do not
suffice in general. (On the other hand, if one only wishes to distinguish among parameters near a
``nonsingular'' parameter, then $r$ inputs are enough \cite[\S2.2]{S02}.)

In applications, it often happens that some of the experiments cannot
be chosen: they are
imposed by the particular experimental setup, or they have already been performed. This motivates the
question studied in this note. Suppose that $r$ inputs $u_1,\dots,u_r$ are prescribed. Is it true
that, for generic $u_{r+1}$, the inputs $u_1,\dots,u_{r+1}$ distinguish $x_0$ from every
parameter that is distinguishable from it? We call such an input $u_{r+1}$ a ``good
completion'' of the prescribed inputs.

Some hypothesis is clearly needed. If the prescribed inputs carry no information at all (for
instance, if each $\beta(\cdot,u_i)$ is constant), then a single additional input need not be
enough; see Example~\ref{ex:sine}. The natural minimal hypothesis would then be that at least
\emph{one} good completion exists. Perhaps surprisingly, this is still not enough:
Proposition~\ref{prop:single} gives a very simple example in which exactly one good completion
exists, every other input being bad.

Our main result, Theorem~\ref{thm:jacobian}, gives a sufficient condition in terms of the
``prescribed measurements'', that is, the differences $\beta(x,u_i)-\beta(x_0,u_i)$,
$i=1,\dots,r$, viewed as functions of $x$; together, they form a map from $\R^r$ to $\R^r$.
Consider the parameters that are distinguishable from $x_0$ but not by the prescribed inputs. If
the Jacobian of this map is invertible at each of these parameters, then a generic $u_{r+1}$ is
a good completion. Nothing is assumed at $x_0$ itself, nor at the parameters
indistinguishable from it, and furthermore the existence of a good completion is a conclusion, not a
hypothesis. The Jacobian condition fails whenever there is redundancy in the parametrization,
and Theorem~\ref{thm:rank} replaces it by a rank condition that takes such redundancy into
account. In both results, the set of good completions is residual and of full measure, but it
might not be open, even for very simple responses (Example~\ref{ex:notopen}).

We remark that, in systems and control theory, the parameters $x$ might be
the components of the initial state of a system that we
want to observe through experimental measurements
\cite{mct}. There, an input may be a time-dependent stimulus applied to a
differential equation, and our results apply to that problem; see
\cite{S02} for such applications, as well as \cite{S96} for applications of these
ideas to the minimization of loss functions, as done in neural network theory.

The author used Claude, an AI model developed by Anthropic, as an assistant in the preparation
of this note, to work out and check proofs and examples, to draw figures, and to draft the text.

\section{Setting and notation}\label{sec:setting}

Throughout, the response is a real-analytic function $\beta:\R^r\times\R^m\to\R$. (Everything
below holds, with the same proofs, if $\R^r$ is replaced by an open subset of $\R^r$ and $\R^m$
by a connected open subset of $\R^m$; we use the whole spaces only to simplify notation. In fact,
much less than joint analyticity is used in our main results, see Remark~\ref{rem:used}.)
Following \cite{S02}, we say that two parameters $x,x'\in\R^r$ are \emph{indistinguishable},
and write $x\sim x'$, if $\beta(x,\cdot)\equiv\beta(x',\cdot)$.

We fix a base parameter $x_0$. Since $x_0+x\sim x_0+x'$ if and only if
$\beta(x_0+x,\cdot)-\beta(x_0,\cdot)\equiv\beta(x_0+x',\cdot)-\beta(x_0,\cdot)$, we may replace
$\beta(x,u)$ by $\beta(x_0+x,u)-\beta(x_0,u)$. So we assume, without loss of generality, that
the base parameter is $x_0=0$ and that $\beta(0,\cdot)\equiv0$.

\begin{definition}\label{def:main}
\leavevmode
\begin{enumerate}[label=(\alph*)]
\item $I:=\{x\in\R^r:\ \beta(x,\cdot)\equiv0\}$ is the set of parameters indistinguishable from
  $0$. It is closed (an intersection of zero sets of the continuous functions $\beta(\cdot,u)$),
  and it contains $0$.
\item The \emph{prescribed inputs} are $u_1,\dots,u_r\in\R^m$, and the \emph{prescribed
  measurements} are given by the map $F:\R^r\to\R^r$,
  \[
    F(x):=(\beta(x,u_1),\dots,\beta(x,u_r)).
  \]
\item $Z:=\{x\notin I:\ F(x)=0\}$ is the set of parameters that are distinguishable from $0$,
  but not by the prescribed inputs.
\item For $x\in\R^r$, we let $N_x:=\{u\in\R^m:\ \beta(x,u)=0\}$.
\item An input $u$ is a \emph{good completion} if the equalities
  $\beta(x,u_1)=\dots=\beta(x,u_r)=\beta(x,u)=0$ imply $x\in I$, and a \emph{bad completion}
  otherwise. We denote by $B$ the set of bad completions.
\item We say that \emph{global identifiability} holds if $I=\{0\}$. We refer to this property
  as (H).
\end{enumerate}
\end{definition}

Observe that $Z$ is a union of $\sim$-classes, and that $N_x$ depends only on the class of $x$.
A good completion $u$ distinguishes $0$, using only the inputs $u_1,\dots,u_r,u$, from every
parameter that can be distinguished from $0$ at all. Under (H), this means that $F(x)=0$ and
$\beta(x,u)=0$ imply $x=0$.

When $r=m=1$, all these objects can be read off the zero set of $\beta$ in the $(x,u)$-plane. The
set $Z$ consists of the $x\notin I$ such that $(x,u_1)$ lies on this zero set, and $N_x$ consists
of the $u$ such that $(x,u)$ lies on it. So an input $u$ is bad if and only if the horizontal
line at height $u$ meets the zero set at some point $(x,u)$ with $x\in Z$. Figures~\ref{fig:single} and~\ref{fig:sine} below use this picture.

\begin{lemma}\label{lem:union}
$B=\bigcup_{x\in Z}N_x$.
\end{lemma}

\begin{proof}
An input $u$ is bad if and only if there is some $x\notin I$ with $F(x)=0$ and $\beta(x,u)=0$,
that is, some $x\in Z$ with $u\in N_x$.
\end{proof}

\begin{definition}[\cite{S96}]\label{def:generic}
A subset of $\R^n$ is \emph{analytically thin} if it is contained in a countable union of
embedded analytic submanifolds of positive codimension. A property of $u\in\R^n$ holds for
\emph{generic} $u$ if the set of $u$ for which it fails is analytically thin.
\end{definition}

An analytically thin set has measure zero and is meager, that is, a countable union of nowhere
dense sets \cite[Appendix~A]{S96}. So the set where a generic property holds is residual (hence
dense, by Baire's theorem) and of full measure. (The word ``generic'' is sometimes reserved for
properties that hold on an open dense set. We do not use it in that sense, and
Example~\ref{ex:notopen} shows that, in our setting, it could not be so used.)

The following fact is elementary and well known; see, for instance, \cite{M20} for a short proof
that such zero sets have measure zero. It is also used in \cite[proof of Theorem~1]{S96} and
\cite[proof of Lemma~2.1]{S02}. For completeness, we include a proof in the Appendix.

\begin{lemma}[zero sets]\label{lem:zeroset}
Let $g:\R^m\to\R$ be analytic, with $g\not\equiv0$. Then $\{g=0\}$ is closed, has empty
interior and measure zero, and is analytically thin.
\end{lemma}

We now recall, in our notation, the result that motivates this note.

\begin{proposition}[{\cite[Theorem~1]{S96}}; see also {\cite[\S6.10]{S02}}]\label{prop:rplusone}
For generic $(u_1,\dots,u_{r+1})\in(\R^m)^{r+1}$: if $\beta(x,u_i)=0$ for $i=1,\dots,r+1$, then
$x\in I$.
\end{proposition}

\begin{proof}[Sketch of proof, following \cite{S96}]
Let $\Omega:=\R^r\setminus I$, which is open. For $q\ge1$, consider the ``incidence set''
\[
  G_q:=\{(x,u_1,\dots,u_q)\in\Omega\times(\R^m)^q:\ \beta(x,u_i)=0\ \text{for } i=1,\dots,q\}.
\]
Its fiber over each $x\in\Omega$ is $N_x^q$, which has dimension at most $q(m-1)$ by
Lemma~\ref{lem:zeroset}. So $G_q$ has dimension at most $r+q(m-1)$. The bad $q$-tuples form the
projection of $G_q$ onto $(\R^m)^q$, so they form a set of dimension at most
$r+q(m-1)=qm-(q-r)$, which is less than $qm$ if and only if $q\ge r+1$. The dimension theory of
($\sigma$-)analytic sets that justifies these naive counts is summarized in
\cite[Appendix~A]{S96}.
\end{proof}

Observe that, for $q=r$, the count only says that the bad $r$-tuples form a set of dimension at
most $rm$, the dimension of the whole space $(\R^m)^r$. The next example shows that this is not a
weakness of the argument. We call Proposition~\ref{prop:rplusone} ``pointed'' because it is
global in $x$ but concerns a single base point $x_0$. It should not be confused with the local
result \cite[Proposition~2.2]{S02}, by which $r$ inputs distinguish among the parameters near a
nonsingular parameter (see Section~\ref{sec:rank}).

\begin{example}[$r$ inputs never suffice]\label{ex:sine}
Let $m=1$ and
\[
  \beta(x,u):=\sin(x_1u+x_2u^2+\dots+x_ru^r).
\]
(For larger $m$, let $\beta$ depend only on the first coordinate of $u$.)
\begin{itemize}
\item $I=\{0\}$. Indeed, for $x\neq0$, $p_x(u):=\sum_kx_ku^k$ is a nonzero polynomial with
  $p_x(0)=0$, so $0<|p_x(u)|<\pi$, and thus $\beta(x,u)\neq0$, for all small $u\neq0$.
\item No $r$ inputs distinguish $0$. Given $u_1,\dots,u_r$, let $V:=(u_i^{\,k})_{i,k=1}^r$, so
  that the $i$th entry of $F(x)$ is $\sin((Vx)_i)$. The set $\{x:\ Vx\in\pi\Z^r\}$ is the lattice
  $\pi V^{-1}\Z^r$ if $V$ is invertible, and it contains the nonzero subspace $\ker V$
  otherwise. In either case it contains some $x\neq0$, and $F(x)=0$ for this $x$.
\item The obstruction is global, not local. If $u_1,\dots,u_r$ are distinct and nonzero, then
  $V$ is invertible (a Vandermonde matrix with its rows multiplied by the $u_i$), and $V=DF(0)$.
  So these inputs distinguish $0$ from all nearby parameters; the parameters that they fail to
  distinguish from $0$ are the nonzero points of the lattice.
\item The good $(r+1)$-tuples have empty interior. Let $G\subset\Q$ be finite, and let $d$ be a
  positive integer with $dG\subset\Z$. Then $x:=(\pi d,0,\dots,0)\neq0$ satisfies
  $\beta(x,u)=\sin(\pi du)=0$ for all $u\in G$. So no finite set of rational inputs distinguishes
  $0$. Since $\Q^{r+1}$ is dense, the good $(r+1)$-tuples, which form a residual set of full
  measure by Proposition~\ref{prop:rplusone}, have empty interior. (Of course, $\beta$ is not
  definable in any o-minimal structure, since $\sin$ has infinitely many zeros; see
  \cite[Appendix~B]{S96} and \cite{MS93} for details on o-minimal structures.)
\item When $r=1$, a pair $\{u_1,u_2\}$ distinguishes $0$ if and only if $u_1u_2\neq0$ and
  $u_1/u_2\notin\Q$. Indeed, if $u_1u_2\neq0$ and $u_1/u_2=k/l$ with integers $k,l\neq0$, then
  $x:=\pi l/u_2$ gives $xu_2=\pi l$ and $xu_1=\pi k$; if, say, $u_1=0$, then any nonzero $x$
  with $xu_2\in\pi\Z$ works. Conversely, $\sin(xu_1)=\sin(xu_2)=0$ with $x\neq0$ forces
  $xu_1,xu_2\in\pi\Z$, and thus $u_1/u_2\in\Q$ or $u_1u_2=0$.
\end{itemize}
\end{example}

The following two examples show that $r$ inputs may not suffice even for polynomial responses,
or for responses linear in the input. In both of them, and in contrast with
Example~\ref{ex:sine}, the good $(r+1)$-tuples of scalar inputs form an open dense set.

\begin{example}[a polynomial response]\label{ex:poly}
Let $m=1$ and $\beta(x,u):=|x|^2\prod_{k=1}^r(1+x_ku-x_k^2)$. The $k$th factor is $\equiv1$ if
$x_k=0$; otherwise it is a polynomial of degree one in $u$, with only root $x_k-1/x_k$. So
$I=\{0\}$. Given $u_1,\dots,u_r$, the numbers $x_k:=\tfrac12\bigl(u_k+\sqrt{u_k^2+4}\bigr)>0$
satisfy $x_k-1/x_k=u_k$, so that $x:=(x_1,\dots,x_r)\neq0$ satisfies $F(x)=0$. Thus, no $r$
inputs distinguish $0$. On the other hand, for $x\neq0$ the zero set $N_x$ has at most $r$
elements, so any $r+1$ distinct inputs distinguish $0$. Conversely, if the entries of an
$(r+1)$-tuple take at most $r$ distinct values $w_1,\dots,w_s$, then the same construction (with
$x_k$ defined from $w_k$ for $k\le s$, and $x_k:=0$ for $k>s$) shows that the tuple does not
distinguish $0$. So the bad $(r+1)$-tuples form exactly the ``big diagonal''. For $r\ge2$, the
simpler response $|x|^2\prod_{k=1}^r(u-x_k)$ has the same properties: given $u_1,\dots,u_r$,
take $x:=(u_1,\dots,u_r)$, or $x:=e_1$ if all $u_i$ vanish. (This fails for $r=1$, where $\{0\}$
distinguishes $0$.)
\end{example}

\begin{example}[responses linear in the input]\label{ex:linear}
Let $m=r+1$ and $\beta(x,u):=f(x)\cdot u$, where $f:\R^r\to\R^{r+1}$ is analytic and
$f^{-1}(0)=\{0\}$. Then $I=\{0\}$, and a set $U_0$ of inputs distinguishes $0$ if and only if
$f(x)\notin U_0^\perp$ for every $x\neq0$. Every set of $r$ vectors in $\R^{r+1}$ is orthogonal
to some line through the origin, and every such line is the orthogonal complement of the span of
$r$ vectors. Thus, no $r$ inputs distinguish $0$ if and only if every line through the origin
meets $f(\R^r\setminus\{0\})$. This is a pointed analog of \cite[Proposition~3.1]{S02}, where
the corresponding criterion for universal distinguishing sets involves all the secants of the
image of $f$; here, only the chords from the single point $f(0)=0$ enter.
\begin{itemize}
\item For $r=1$, the spiral $f(x):=x(\cos x,\sin x)$ of \cite[Lemma~3.3]{S02} meets every line
  through the origin. Composing with $\psi(u):=(1,u)$ we obtain the scalar response
  $\beta(x,u)=x(\cos x+u\sin x)$, with $m=1$. A single input $u$ never suffices, since
  $\cot x=-u$ has a solution $x\in(0,\pi)$. Two distinct inputs $u_1\neq u_2$ always suffice: if
  $x\neq0$ and $\beta(x,u_1)=\beta(x,u_2)=0$, then subtracting gives $\sin x=0$, so that
  $\beta(x,u_1)=x\cos x=\pm x\neq0$, a contradiction.
\item For general $r$, let $a\in\R^r\setminus\{0\}$ and
  $f(x):=|x|^2\bigl(2(x-a),\,|x-a|^2-1\bigr)$. Observe that
  $f(x)=|x|^2(1+|x-a|^2)\,\sigma(x-a)$, where $\sigma(y):=(2y,|y|^2-1)/(1+|y|^2)$ is the inverse
  stereographic projection, a bijection of $\R^r$ onto $S^r\setminus\{e_{r+1}\}$. So
  $f^{-1}(0)=\{0\}$, and the directions $f(x)/|f(x)|$, $x\neq0$, fill
  $S^r\setminus\{e_{r+1},\sigma(-a)\}$. A line through the origin meets $S^r$ at two antipodal
  points, and it misses $f(\R^r\setminus\{0\})$ only if both of them belong to
  $\{e_{r+1},\sigma(-a)\}$, that is, only if $\sigma(-a)=-e_{r+1}$, which happens only for $a=0$.
  (With $a=0$, the vertical line is reached only at $x=0$.) Composing with
  $\psi(u):=(1,u,\dots,u^r)$ we obtain a scalar response $\beta(x,u)=f(x)\cdot\psi(u)$, still with
  $I=\{0\}$, for which no $r$ inputs suffice, because any $r$ vectors $\psi(u_i)$ are orthogonal
  to some line. On the other hand, any $r+1$ distinct scalar inputs suffice, because the
  corresponding vectors $\psi(u_i)$ span $\R^{r+1}$.
\end{itemize}
\end{example}

\begin{remark}[linearity in the parameter is not enough]\label{rem:linx}
If $\beta(x,u)=x\cdot g(u)$, then $I=\{0\}$ if and only if $g(\R^m)$ spans $\R^r$, and in that
case $r$ generic inputs do suffice. Indeed, $(u_1,\dots,u_r)\mapsto\det[g(u_1),\dots,g(u_r)]$ is
then an analytic function that is not identically zero, its zero set is analytically thin by
Lemma~\ref{lem:zeroset}, and outside of it $F(x)=0$ forces $x=0$.
\end{remark}

\section{Some hypothesis is needed}\label{sec:counterexample}

We now show that, even when a good completion exists, the set of good completions may be very
small.

\begin{proposition}\label{prop:single}
Let $r\ge1$, let $u_1,\dots,u_r$ be distinct nonzero real numbers, $m=1$,
$P(u):=\prod_{i=1}^r(u-u_i)$, and
\[
  \beta(x,u):=\sum_{k=2}^rx_ku^{k-2}+P(u)\,x_1(1-x_1u)
\]
(the sum is empty when $r=1$). Then $I=\{0\}$, $u=0$ is a good completion, and every $u\neq0$ is
a bad completion. So $0$ is the only good completion.
\end{proposition}

\begin{proof}
\leavevmode
\begin{itemize}
\item $I=\{0\}$. If $x_1\neq0$, then $\beta(x,\cdot)$ is a polynomial in which the coefficient
  of $u^{r+1}$ is $-x_1^2\neq0$, since the sum has degree at most $r-2$. If $x_1=0$ and $x\neq0$,
  then $\beta(x,\cdot)=\sum_kx_ku^{k-2}$ is a nonzero polynomial.
\item The set $Z$. Since $P(u_i)=0$ for all $i$, we have $\beta(x,u_i)=\sum_kx_ku_i^{\,k-2}$. The
  $r\times(r-1)$ matrix $(u_i^{\,j})_{1\le i\le r,\,0\le j\le r-2}$ has rank $r-1$, because the
  $u_i$ are distinct. So $F(x)=0$ if and only if $x_2=\dots=x_r=0$, and
  $Z=\{(t,0,\dots,0):\ t\neq0\}$. In words, the prescribed inputs determine $x_2,\dots,x_r$, and
  they give no information about $x_1$.
\item $u=0$ is good. For $x=(t,0,\dots,0)\in Z$, we have $\beta(x,0)=P(0)\,t\neq0$, since
  $P(0)=\prod_i(-u_i)\neq0$.
\item Every other input is bad. For $u\notin\{0,u_1,\dots,u_r\}$, the parameter
  $x:=(1/u,0,\dots,0)\in Z$ satisfies $\beta(x,u)=P(u)\,u^{-1}(1-1)=0$. Each $u_i$ is bad as
  well, since $\beta(x,u_i)=0$ for every $x\in Z$.\qedhere
\end{itemize}
\end{proof}

\begin{figure}[t]
\centering
\begin{tikzpicture}
\begin{axis}[zeroplane, width=0.66\textwidth, height=0.44\textwidth,
    xmin=-4.3, xmax=4.3, ymin=-3.1, ymax=3.1, xlabel={$x$}, ylabel={$u$}]
  % I: the line x=0
  \addplot[indist] coordinates {(0,-3.1) (0,3.1)};
  % the prescribed input u=u_1=1: the whole line is in the zero set
  \addplot[zeroset] coordinates {(-4.3,1) (4.3,1)};
  % the hyperbola xu=1
  \addplot[zeroset, samples=80, domain=0.3:4.3] {1/x};
  \addplot[zeroset, samples=80, domain=-4.3:-0.3] {1/x};
  % the only good completion, u=0
  \addplot[line width=1.6pt, blue!70!black] coordinates {(-4.3,0) (4.3,0)};
  % a bad completion u=c and its witness x=1/c
  \addplot[dashed, red!75!black, thick] coordinates {(-4.3,-1.5) (4.3,-1.5)};
  \addplot[only marks, mark=*, red!75!black] coordinates {(-0.6667,-1.5)};
  \node[font=\small, anchor=west] at (axis cs:2.6,1.3) {$u=u_1$};
  \node[font=\small, anchor=west] at (axis cs:0.45,2.75) {$xu=1$};
  \node[font=\small, anchor=west] at (axis cs:0.1,-2.75) {$I$};
  \node[font=\small, anchor=north east, red!75!black] at (axis cs:4.2,-1.6) {$u=c$};
  \node[font=\small, anchor=north east, red!75!black] at (axis cs:-0.75,-1.6) {$x=1/c$};
  \node[font=\small, anchor=south, blue!70!black] at (axis cs:-2.9,0.05) {$u=0$};
\end{axis}
\end{tikzpicture}
\caption{Proposition~\ref{prop:single} with $r=1$ and $u_1=1$. The zero set of
$\beta(x,u)=(u-1)\,x\,(1-xu)$ consists of the line $x=0$ (which is $I$, in gray), the line $u=u_1$
(the prescribed input, which gives no information, so that $Z=\R\setminus\{0\}$), and the
hyperbola $xu=1$. An input $u$ is bad if the horizontal line at height $u$ meets the zero set off
the line $x=0$. This happens for every $u=c\neq0$ (dashed), at $x=1/c$, but not for $u=0$: the
witness $x=1/u$ escapes to infinity as $u\to0$.}
\label{fig:single}
\end{figure}
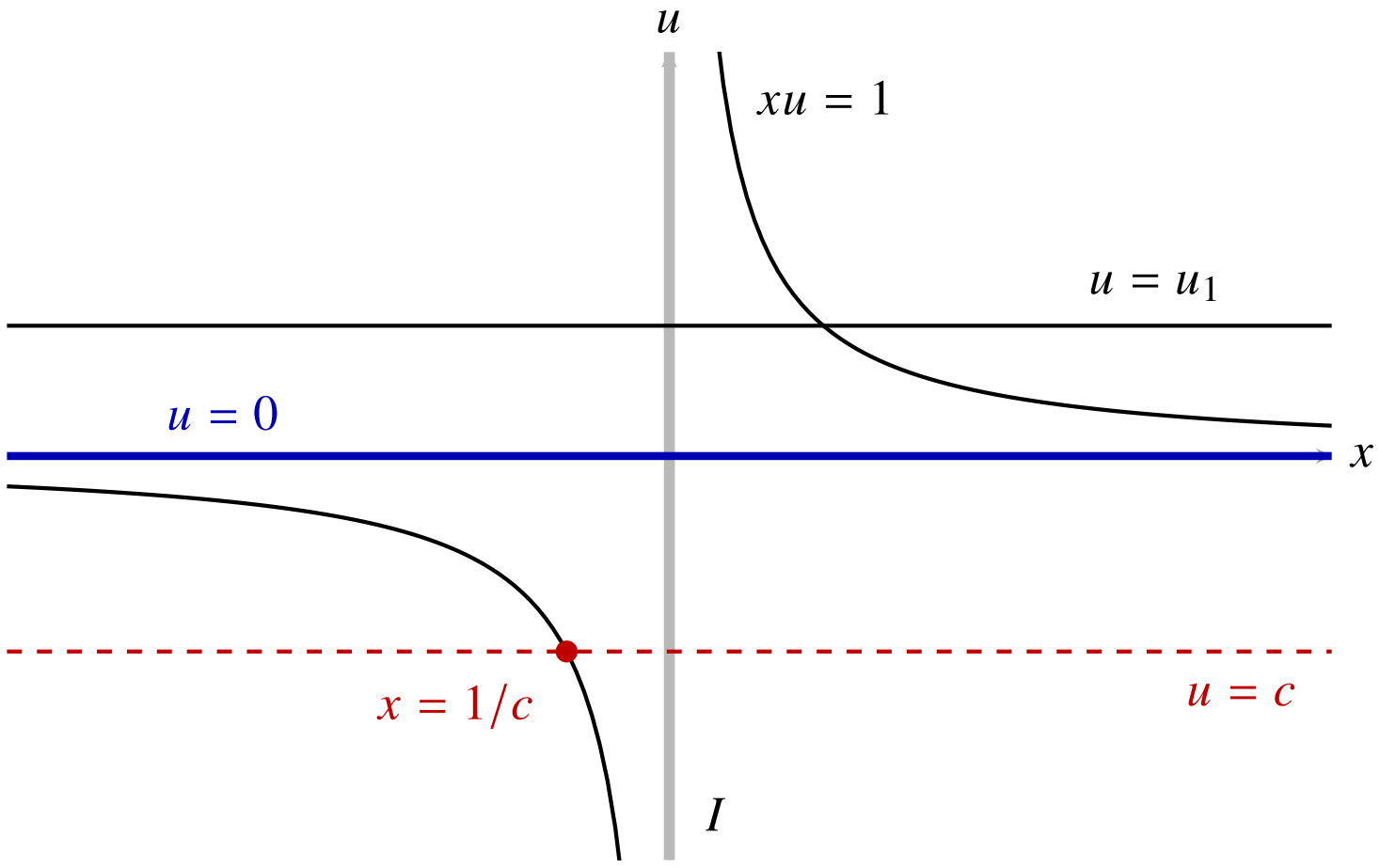

Observe that the parameter $x=(1/u,0,\dots,0)$ that witnesses the badness of $u$ escapes to
infinity as $u\to0$. This is why the good completion $u=0$ can be a limit of bad ones.
Figure~\ref{fig:single} shows the case $r=1$.

\begin{remark}\label{rem:single}
\leavevmode
\begin{itemize}
\item If $1-x_1u$ is replaced by $x_1^2-u$, then $I=\{0\}$ still (the coefficient of $u^{r+1}$
  becomes $-x_1$), $Z$ is unchanged, and $\beta(x,u)=P(u)\,t\,(t^2-u)$ for $x=(t,0,\dots,0)\in Z$.
  So the good completions are now the points of $(-\infty,0]\setminus\{u_1,\dots,u_r\}$: a set
  with nonempty interior, but not dense.
\item When $r=1$, the prescribed input in Proposition~\ref{prop:single} does not work, because
  $\beta(\cdot,u_1)\equiv0$. This cannot be avoided: if $r=1$ and $\beta(\cdot,u_1)\not\equiv0$,
  then $Z$ is contained in the zero set of the nonzero analytic function $F$ of one variable,
  which is discrete, so $Z$ is countable and Proposition~\ref{prop:countable} below applies.
\item When $r=2$, the two prescribed equations coincide (both give $x_2=0$). When $r\ge3$, they
  are distinct linear equations in $(x_2,\dots,x_r)$.
\end{itemize}
\end{remark}

\section{The Jacobian condition}\label{sec:jacobian}

By Lemma~\ref{lem:union}, $B$ is the union of the zero sets $N_x$, $x\in Z$, each of which is
small by Lemma~\ref{lem:zeroset}. In the example in Proposition~\ref{prop:single}, $Z$ is a curve,
so that the union is uncountable. Countability is enough.

\begin{proposition}\label{prop:countable}
If $Z$ is countable, then $B$ is analytically thin.
\end{proposition}

\begin{proof}
By Lemma~\ref{lem:union}, $B$ is a countable union of sets $N_x$, $x\in Z$. For $x\in Z$ we
have $x\notin I$, so $\beta(x,\cdot)\not\equiv0$, and $N_x$ is analytically thin by
Lemma~\ref{lem:zeroset}. A countable union of analytically thin sets is analytically thin.
\end{proof}

Note that no existence assumption is needed. The following two lemmas are elementary.

\begin{lemma}[isolated zeros]\label{lem:isolated}
Suppose that $F(\xb)=0$ and that $A:=DF(\xb)$ is invertible. Then there is some $\delta>0$ such
that $F(x)\neq0$ whenever $0<|x-\xb|<\delta$.
\end{lemma}

\begin{proof}
When $F$ is continuously differentiable near $\xb$, this follows at once from the inverse
function theorem, by which $F$ is one-to-one near $\xb$. Differentiability at $\xb$ is enough,
however. Let $c:=\|A^{-1}\|^{-1}>0$, so that $|Ah|\ge c|h|$ for all $h$. Since
$F(\xb+h)=Ah+o(|h|)$, we have $|F(\xb+h)|\ge c|h|/2>0$ for all small $h\neq0$.
\end{proof}

\begin{lemma}\label{lem:countable}
A subset $S$ of $\R^r$ all of whose points are isolated in $S$ is countable.
\end{lemma}

\begin{figure}[t]
\centering
\begin{tikzpicture}
\begin{axis}[zeroplane, width=0.8\textwidth, height=0.44\textwidth,
    xmin=-8.2, xmax=8.2, ymin=-2.35, ymax=2.35, xlabel={$x$}, ylabel={$u$}]
  % I: the line x=0
  \addplot[indist] coordinates {(0,-2.35) (0,2.35)};
  % the hyperbolas xu = k pi, k = 1,...,5, in all four quadrants
  \pgfplotsinvokeforeach{1,2,3,4,5,6}{
    \addplot[zeroset, thin, samples=80, domain={#1*pi/2.35}:8.2] {#1*pi/x};
    \addplot[zeroset, thin, samples=80, domain=-8.2:{-#1*pi/2.35}] {#1*pi/x};
    \addplot[zeroset, thin, samples=80, domain={#1*pi/2.35}:8.2] {-#1*pi/x};
    \addplot[zeroset, thin, samples=80, domain=-8.2:{-#1*pi/2.35}] {-#1*pi/x};
  }
  % the prescribed input u = u_1 = 1
  \addplot[dashed, thick, blue!70!black] coordinates {(-8.2,1) (8.2,1)};
  % vertical lines through two points of Z
  \addplot[densely dotted, thick, red!75!black] coordinates {(pi,-2.35) (pi,2.35)};
  \addplot[densely dotted, thick, red!75!black] coordinates {(2*pi,-2.35) (2*pi,2.35)};
  % the bad inputs that they contribute
  \addplot[only marks, mark=o, mark size=2.2pt, red!75!black]
    coordinates {(pi,-2) (pi,-1) (pi,0) (pi,1) (pi,2)};
  \addplot[only marks, mark=o, mark size=2.2pt, red!75!black]
    coordinates {(2*pi,-2) (2*pi,-1.5) (2*pi,-1) (2*pi,-0.5) (2*pi,0) (2*pi,0.5) (2*pi,1)
                 (2*pi,1.5) (2*pi,2)};
  % the points of Z
  \addplot[only marks, mark=*, mark size=2pt, blue!70!black]
    coordinates {(-2*pi,1) (-pi,1) (pi,1) (2*pi,1)};
  \node[font=\small, anchor=south west, blue!70!black, fill=white, inner sep=1pt]
    at (axis cs:-8.1,1.08) {$u=u_1$};
  \node[font=\small, anchor=west] at (axis cs:0.12,-2.1) {$I$};
  \node[font=\small, anchor=south, red!75!black] at (axis cs:pi,2.35) {$x=\pi$};
  \node[font=\small, anchor=south, red!75!black] at (axis cs:2*pi,2.35) {$x=2\pi$};
\end{axis}
\end{tikzpicture}
\caption{Theorem~\ref{thm:jacobian} for $\beta(x,u)=\sin(xu)$ and $u_1=1$
(Example~\ref{ex:notopen}). The zero set of $\beta$ consists of the hyperbolas $xu=k\pi$,
$k\neq0$, and the two axes (the line $x=0$ is $I$, in gray). The horizontal line $u=u_1$ (dashed)
meets the hyperbolas transversally, which is the Jacobian condition, at the isolated points
$x=k\pi$ that form $Z$ (dots). Each $x\in Z$ contributes the countable set $N_x$ of bad inputs,
read off the vertical line through $x$ (circles, shown for $x=\pi$ and $x=2\pi$). Altogether,
$B=\Q$ is countable, hence thin, but dense.}
\label{fig:sine}
\end{figure}
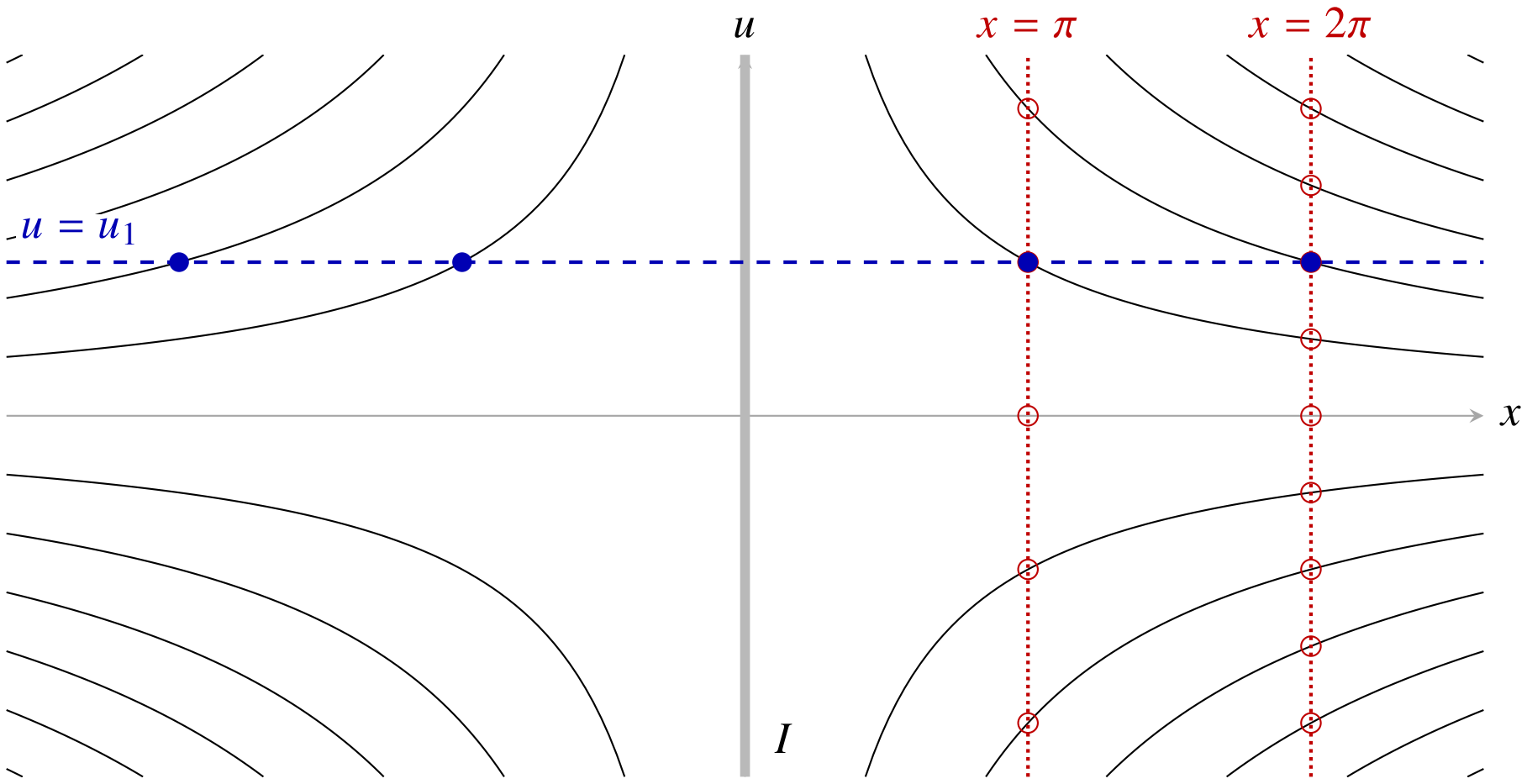

The idea of the proof of the next theorem is very simple. A completion $u_{r+1}$ is bad only if
it is a zero of $\beta(x,\cdot)$ for some $x\in Z$, and for each single $x$ these zeros form a
thin set (a hypersurface, at worst). The Jacobian condition says that each solution in $Z$ of the
$r$ equations $F(x)=0$ in the $r$ unknowns $x$ is nondegenerate, hence isolated, so that there
are only countably many of them; and a countable union of thin sets is still thin, so that a
generic $u_{r+1}$ avoids all of them. Figure~\ref{fig:sine} illustrates this when $r=m=1$.

\begin{theorem}\label{thm:jacobian}
Assume that $DF(x)$ is invertible for every $x\in Z$. Then $Z$ is countable, and $B$ is
analytically thin. Hence, a generic $u_{r+1}$ is a good completion.
\end{theorem}

\begin{proof}
By Lemma~\ref{lem:isolated}, every point of $Z$ is isolated in $F^{-1}(0)$, which contains $Z$.
So $Z$ is countable by Lemma~\ref{lem:countable}, and Proposition~\ref{prop:countable} applies.
\end{proof}

\begin{corollary}\label{cor:identifiable}
Assume (H), and that $DF(x)$ is invertible for every $x\in Z$. Then, for generic $u_{r+1}$: if
$F(x)=0$ and $\beta(x,u_{r+1})=0$, then $x=0$.
\end{corollary}

\begin{remark}[what is used]\label{rem:used}
\leavevmode
\begin{itemize}
\item Theorem~\ref{thm:jacobian} only uses that $\beta(x,\cdot)$ is analytic for each $x\in Z$
  (in Lemma~\ref{lem:zeroset}) and that $F$ is differentiable at the points of $Z$ (in
  Lemma~\ref{lem:isolated}). Joint analyticity of $\beta$ is not needed.
\item Nothing is assumed at the points of $I$; in particular, $DF(0)$ may be singular. In fact,
  the Jacobian condition could not, in general, be imposed on all of $F^{-1}(0)\setminus\{0\}$.
  As an example, suppose that $I$ contains a $C^1$ curve $\gamma$ with $\gamma(0)=x\in
  I\setminus\{0\}$ and $\gamma'(0)\neq0$. Then $F\circ\gamma\equiv0$ gives $DF(x)\gamma'(0)=0$, so
  $DF(x)$ is singular.
\item The existence of a good completion is a conclusion, not a hypothesis.
\item The normalization $\beta(0,\cdot)\equiv0$ plays no role in the proofs, besides placing $0$
  in $I$.
\end{itemize}
\end{remark}

\begin{example}[the Jacobian condition is not necessary]\label{ex:notnecessary}
We consider the following very simple example: $r=m=1$, $\beta(x,u):=x(x-u)^2$, and $u_1\neq0$.
Then $I=\{0\}$, $F(x)=x(x-u_1)^2$, and $Z=\{u_1\}$. So $F'(u_1)=0$, and yet
$B=N_{u_1}=\{u_1\}$. (Of course, $Z$ is finite here, so Proposition~\ref{prop:countable}
applies.)
\end{example}

\begin{example}[the good set need not be open]\label{ex:notopen}
Let $r=m=1$, $\beta(x,u):=\sin(xu)$, and $u_1\neq0$. Then $I=\{0\}$,
$Z=\{k\pi/u_1:\ k\in\Z\setminus\{0\}\}$, and $F'(x)=u_1\cos(xu_1)=\pm u_1\neq0$ on $Z$, so
Theorem~\ref{thm:jacobian} applies. But $N_{k\pi/u_1}=\{u:\ ku/u_1\in\Z\}$, so that
\[
  B=\{u\in\R:\ u/u_1\in\Q\},
\]
which is dense (see Figure~\ref{fig:sine}). So, in Theorem~\ref{thm:jacobian}, ``generic''
cannot be improved to ``open and dense'' without further hypotheses (such as definability; see
Section~\ref{sec:discussion}). Example~\ref{ex:sine} with distinct nonzero prescribed inputs also
satisfies the hypothesis of Theorem~\ref{thm:jacobian}, since
$DF(x)=\diag(\cos((Vx)_i))\,V$, and $\cos((Vx)_i)=\pm1$ for $x\in Z$.
\end{example}

\begin{remark}[generic prescribed inputs]\label{rem:genericprescribed}
For generic $(u_1,\dots,u_r)\in(\R^m)^r$, the set $Z$ is countable, so that
Proposition~\ref{prop:countable} applies. Here is a sketch, which uses joint analyticity. By the
count in the proof of Proposition~\ref{prop:rplusone}, the incidence set $G_r$ has dimension at
most $rm$. By the stratification result \cite[Fact~A.1]{S96}, $G_r$ is a countable union of
pieces on each of which the projection onto $(\R^m)^r$ is, up to a diffeomorphism, a projection
$\R^n\times Q\to Q$. The pieces with $n\ge1$ project onto sets of dimension at most $rm-1$, whose
union is analytically thin. For $(u_1,\dots,u_r)$ outside of this union, the fiber of the
projection, which is $Z$, meets each of the remaining pieces in at most one point, and is
therefore countable. So the difficulty concerns special prescribed sets only (special, of course,
relative to the response; in Proposition~\ref{prop:single}, the response was built from the
prescribed inputs).
\end{remark}

\section{Redundancy in the parametrization}\label{sec:rank}

Under the hypothesis of Theorem~\ref{thm:jacobian}, every point of $Z$ is isolated. Since $Z$ is
a union of $\sim$-classes, every class meeting $Z$ must then be discrete. So
Theorem~\ref{thm:jacobian} never applies when there is redundancy in the parametrization along
$Z$. For example, if $\beta(x,u)=\tilde\beta(\varphi(x),u)$ with $\varphi:\R^r\to\R^s$ and $s<r$,
then $\rank DF\le s$ everywhere. We now take such redundancy into account. Let $\nabla_x$ denote
the gradient with respect to $x$.

\begin{definition}[{\cite[\S2.2]{S02}}]\label{def:nonsingular}
For $x\in\R^r$, let $\rho(x):=\dim\spn\{\nabla_x\beta(x,v):\ v\in\R^m\}$. A parameter $x$ is
\emph{nonsingular} if $\rho$ is constant on a neighborhood of $x$.
\end{definition}

Equivalently, $\rho(x)$ is the largest rank at $x$ of the Jacobian of a map
$\xi\mapsto(\beta(\xi,w_1),\dots,\beta(\xi,w_q))$, over all $q$ and all $w_1,\dots,w_q$; this is
the form of the definition in \cite{S02}. The function $\rho$ is lower semicontinuous, and the
nonsingular parameters form an open dense set \cite[\S2.2]{S02}.

\begin{lemma}[local separation of classes, {\cite[Lemma~2.3]{S02}}]\label{lem:separation}
Let $\xb$ be nonsingular, let $q:=\rho(\xb)$, and let $w_1,\dots,w_q$ be inputs such that the
gradients $\nabla_x\beta(\xb,w_j)$, $j=1,\dots,q$, are linearly independent. Then there is a
neighborhood $V$ of $\xb$ such that, for $x,x'\in V$, the equalities $\beta(x,w_j)=\beta(x',w_j)$,
$j=1,\dots,q$, imply $x\sim x'$.
\end{lemma}

The proof in \cite{S02} uses the constant rank theorem. To be self-contained, let us give a proof
which only uses the inverse function theorem.

\begin{proof}
\leavevmode
\begin{enumerate}
\item Let $K(\xi):=(\beta(\xi,w_1),\dots,\beta(\xi,w_q))$. Since $\xb$ is nonsingular, there is a
  neighborhood $V_0$ of $\xb$ on which $\rho\equiv q$ and $\rank DK\equiv q$. (The rank of $DK$
  cannot drop near $\xb$, by continuity, and it cannot exceed $\rho$.)
\item Choose a linear map $L:\R^r\to\R^{r-q}$ such that the linear map $(DK(\xb),L)$ is
  invertible, and let $\Phi(\xi):=\bigl(K(\xi)-K(\xb),\,L(\xi-\xb)\bigr)\in\R^r$.
\item By the inverse function theorem, $\Phi$ maps some neighborhood $V\subseteq V_0$ of $\xb$
  diffeomorphically onto a cube $C:=(-\varepsilon,\varepsilon)^r$. Let $S:=\Phi^{-1}:C\to V$, so
  that $K(S(z))=K(\xb)+(z_1,\dots,z_q)$ for $z\in C$.
\item Fix $v\in\R^m$. For $\xi\in V$, the $q$ rows of $DK(\xi)$ are linearly independent vectors
  in the $q$-dimensional space $\spn\{\nabla_x\beta(\xi,v'):\ v'\in\R^m\}$, so they span it. Thus
  $\nabla_x\beta(\xi,v)=\sum_{j=1}^qc_j(\xi)\,\nabla_x\beta(\xi,w_j)$ for some scalars
  $c_j(\xi)$.
\item Let $g(z):=\beta(S(z),v)$ for $z\in C$. By the chain rule and steps~3 and~4,
  $Dg(z)=\sum_jc_j(S(z))\,D(K_j\circ S)(z)=\sum_jc_j(S(z))\,e_j^{\mathsf T}$, so that
  $\partial g/\partial z_i\equiv0$ for $i>q$. Since $C$ is convex, $g(z)$ depends only on
  $(z_1,\dots,z_q)$.
\item Now let $x,x'\in V$ with $K(x)=K(x')$. Then $\Phi(x)$ and $\Phi(x')$ have the same first
  $q$ coordinates, so $\beta(x,v)=g(\Phi(x))=g(\Phi(x'))=\beta(x',v)$. Since $v$ was arbitrary,
  $x\sim x'$. (When $q=0$, the argument shows that each $\beta(\cdot,v)$ is constant on $V$.)
  \qedhere
\end{enumerate}
\end{proof}

\begin{theorem}\label{thm:rank}
Assume that every $\xb\in Z$ is nonsingular and satisfies $\rank DF(\xb)=\rho(\xb)$;
equivalently, the gradients $\nabla_x\beta(\xb,u_i)$, $i=1,\dots,r$, span all the gradients
$\nabla_x\beta(\xb,v)$, $v\in\R^m$. Then only countably many $\sim$-classes meet $Z$, $B$ is
analytically thin, and the conclusion of Theorem~\ref{thm:jacobian} holds.
\end{theorem}

\begin{proof}
\leavevmode
\begin{enumerate}
\item Fix $\xb\in Z$ and let $q:=\rho(\xb)$. Since $\rank DF(\xb)=q$, we may choose among
  $u_1,\dots,u_r$ a subfamily $w_1,\dots,w_q$ such that the gradients $\nabla_x\beta(\xb,w_j)$
  are linearly independent.
\item Let $V$ be as in Lemma~\ref{lem:separation}. For $x\in Z\cap V$, we have
  $\beta(x,w_j)=0=\beta(\xb,w_j)$ for all $j$, so that $x\sim\xb$. Thus $Z\cap V$ is contained in
  the class of $\xb$. In other words, the map $x\mapsto\beta(x,\cdot)$ is locally constant on $Z$,
  and each class meeting $Z$ is relatively open in $Z$.
\item The classes meeting $Z$ are pairwise disjoint, relatively open subsets of $Z$, and $Z$ has
  a countable dense subset. Each class contains a point of it, so there are only countably many
  such classes.
\item Since $N_x$ depends only on the class of $x$, Lemma~\ref{lem:union} expresses $B$ as a
  countable union of sets $N_x$, $x\in Z$, each of which is analytically thin by
  Lemma~\ref{lem:zeroset}.\qedhere
\end{enumerate}
\end{proof}

When $\rho=r$ on $Z$, Theorem~\ref{thm:rank} is exactly Theorem~\ref{thm:jacobian}. Indeed,
$\rank DF(\xb)=r$ means that $DF(\xb)$ is invertible, and nonsingularity is then automatic,
because $\rho$ is lower semicontinuous and $\rho\le r$ everywhere.

\begin{remark}[connected components of $Z$]\label{rem:components}
Under the hypothesis of Theorem~\ref{thm:rank}, $\rho$ is locally constant near each point of
$Z$, so $\rho$, and therefore $\rank DF$, is constant on each connected component of $Z$. In fact,
more is true. Step~2 of the proof shows that $x\mapsto\beta(x,\cdot)$ is locally constant on $Z$,
so it is constant on each connected component of $Z$. In other words, each connected component
of $Z$ is contained in a single class. For instance, if $Z$ is connected, then all its points
are indistinguishable from each other, and $B=N_x$ for any $x\in Z$. On the other hand, the
constancy of $\rank DF$ on the connected components of $Z$ is not enough by itself. In
Proposition~\ref{prop:single}, $F$ is linear and $\rank DF\equiv r-1$ everywhere, but $\rho=r$
on $Z$, and every nonzero input is bad.
\end{remark}

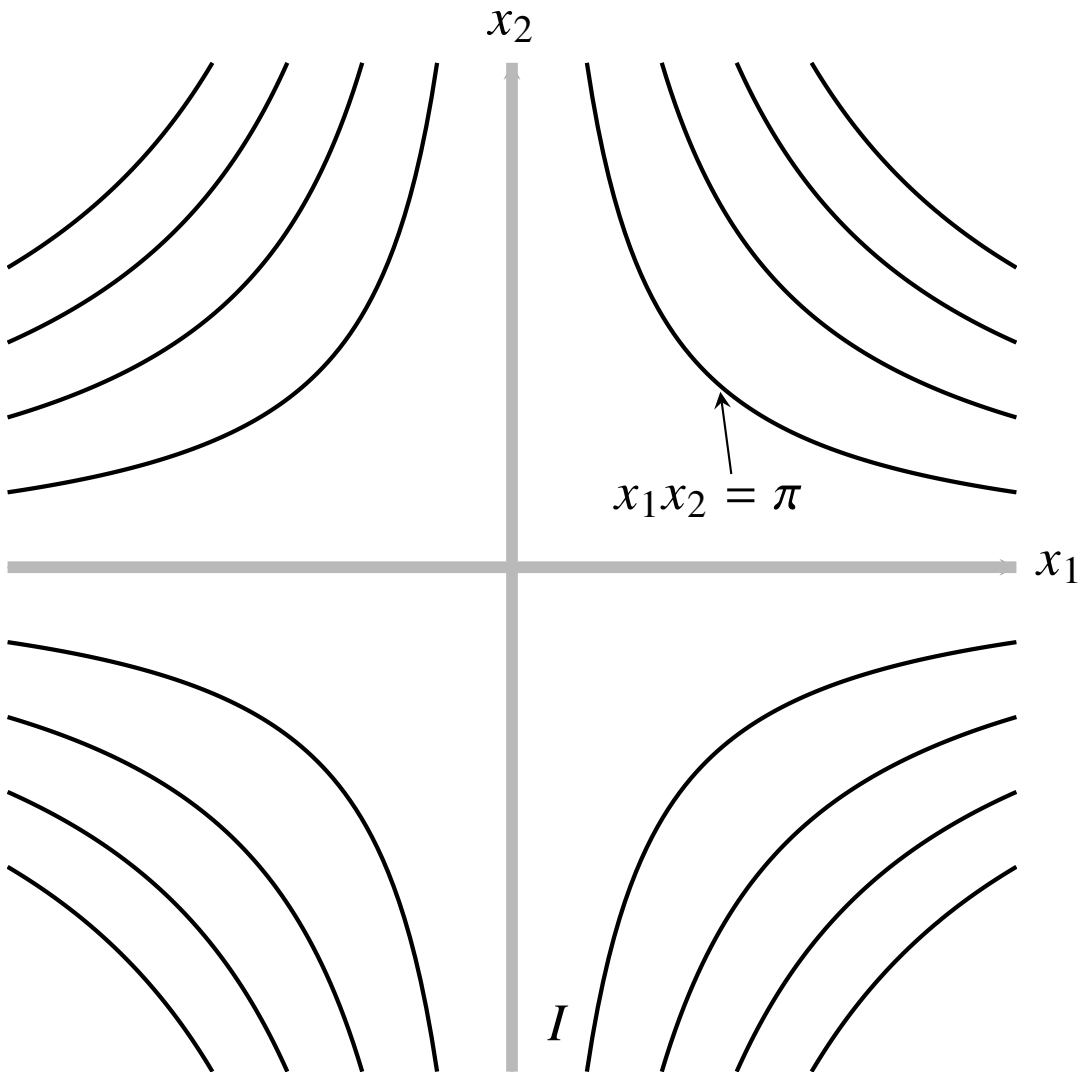
\begin{figure}[t]
\centering
\begin{tikzpicture}
\begin{axis}[zeroplane, width=0.5\textwidth, height=0.5\textwidth,
    xmin=-4.6, xmax=4.6, ymin=-4.6, ymax=4.6, xlabel={$x_1$}, ylabel={$x_2$}]
  % I: the two axes
  \addplot[indist] coordinates {(0,-4.6) (0,4.6)};
  \addplot[indist] coordinates {(-4.6,0) (4.6,0)};
  % Z: the hyperbolas x_1 x_2 = k pi, k = +-1, ..., +-4
  \pgfplotsinvokeforeach{1,2,3,4}{
    \addplot[zeroset, samples=80, domain={#1*pi/4.6}:4.6] {#1*pi/x};
    \addplot[zeroset, samples=80, domain=-4.6:{-#1*pi/4.6}] {#1*pi/x};
    \addplot[zeroset, samples=80, domain={#1*pi/4.6}:4.6] {-#1*pi/x};
    \addplot[zeroset, samples=80, domain=-4.6:{-#1*pi/4.6}] {-#1*pi/x};
  }
  \node[font=\small, anchor=south west] at (axis cs:0.12,-4.5) {$I$};
  \node[font=\small, anchor=west] (lab) at (axis cs:0.75,0.6) {$x_1x_2=\pi$};
  \draw[-stealth, thin] (axis cs:2.0,0.85) -- (axis cs:1.9,1.6);
\end{axis}
\end{tikzpicture}
\caption{Example~\ref{ex:product} with $u_1=1$ and $u_2=2$, in the parameter plane. The set
$Z$ consists of the hyperbolas $x_1x_2=k\pi$, $k\neq0$ (black; four values of $|k|$ are shown),
and $I$ consists of the two axes (gray). The set $Z$ is not discrete, so
Theorem~\ref{thm:jacobian} does not apply. But each hyperbola is a single class, so only
countably many classes meet $Z$, as in Theorem~\ref{thm:rank}.}
\label{fig:product}
\end{figure}

\begin{example}\label{ex:product}
Let $r=2$, $m=1$, and $\beta(x,u):=\sin(x_1x_2u)$.
\begin{itemize}
\item The classes are the level sets of $x_1x_2$ (since $\sin(su)\equiv\sin(s'u)$ only if
  $s=s'$), and $I=\{x_1x_2=0\}$.
\item Since $F$ depends on $x$ only through $x_1x_2$, $\rank DF\le1$ everywhere, and
  Theorem~\ref{thm:jacobian} does not apply (unless $Z$ is empty).
\item On the other hand, $\nabla_x\beta(x,v)=v\cos(x_1x_2v)\,(x_2,x_1)$. All these gradients are
  multiples of the single vector $(x_2,x_1)$, and, when $x\neq0$, some of them are nonzero
  multiples (take $v\neq0$ small enough that $\cos(x_1x_2v)\neq0$). So $\rho(x)=1$ for $x\neq0$
  (and $\rho(0)=0$), and every $x\neq0$ is nonsingular. On $Z$, which does not contain the
  origin, $\beta(x,u_i)=\sin(x_1x_2u_i)=0$, so that $\cos(x_1x_2u_i)=\pm1$ and
  $\nabla_x\beta(x,u_i)\neq0$ if $u_i\neq0$. So the hypothesis of Theorem~\ref{thm:rank} holds
  whenever $(u_1,u_2)\neq(0,0)$.
\item With $u_1=1$ and $u_2=2$, for instance, $Z=\{x:\ x_1x_2\in\pi\Z\setminus\{0\}\}$ and
  $B=\Q$. As Figure~\ref{fig:product} shows, $Z$ is not discrete, but each of its connected
  components is contained in a single class, as in Remark~\ref{rem:components}.
\end{itemize}
\end{example}

\section{Discussion}\label{sec:discussion}

We have seen that one generic input completes $r$ prescribed inputs when the prescribed
measurements have an invertible Jacobian, or more generally a ``full'' rank, at every parameter
that they fail to distinguish from the base point but that is distinguishable from it, and that
some hypothesis of this kind is needed.

When fewer than $r$ inputs are prescribed, the same ideas give an ``interpolation'' between
Proposition~\ref{prop:rplusone} and Theorem~\ref{thm:jacobian}. We only sketch the extension
here.

\begin{proposition}\label{prop:interpolation}
Let $q\le r$, let $u_1,\dots,u_q$ be prescribed, let $F(x):=(\beta(x,u_1),\dots,\beta(x,u_q))$
and $Z:=\{x\notin I:\ F(x)=0\}$, and assume that $\rank DF(x)=q$ for every $x\in Z$. Then $Z$ is
an embedded analytic submanifold of dimension $r-q$, and for generic
$(u_{q+1},\dots,u_{r+1})\in(\R^m)^{r-q+1}$: if $\beta(x,u_i)=0$ for $i=1,\dots,r+1$, then
$x\in I$.
\end{proposition}

\begin{proof}[Sketch of proof]
Since $0$ is a regular value of the restriction of $F$ to the open set $\R^r\setminus I$, the set
$Z$ is an embedded analytic submanifold of dimension $r-q$. The count in the proof of
Proposition~\ref{prop:rplusone}, with $Z$ in place of $\Omega$ and $k$ additional inputs, gives an
incidence set of dimension at most $(r-q)+k(m-1)$, which is less than $km$ if and only if
$k\ge r-q+1$.
\end{proof}

For $q=r$ this is Theorem~\ref{thm:jacobian} (under joint analyticity), and for $q=0$ it is
Proposition~\ref{prop:rplusone}.

Finally, we remark that if $\beta$ is definable in an o-minimal structure (see
\cite[Appendix~B]{S96} and \cite{MS93} for details, and \cite[Theorem~1]{S96} for the
corresponding refinement of Proposition~\ref{prop:rplusone}), then, under the
hypothesis of Theorem~\ref{thm:jacobian}, $Z$ is a discrete definable set, hence finite, and $B$
is a finite union of closed sets with empty interior; so the good completions form an open dense
set. We have not pursued the rank version, nor more refined questions, in this setting.

\appendix

\section{Proof of Lemma~\ref{lem:zeroset}}\label{app:zeroset}

The set $\{g=0\}$ is closed because $g$ is continuous. If it contained a nonempty open set, then
$g\equiv0$ by the identity theorem, since $\R^m$ is connected.

We prove that $\{g=0\}$ has measure zero by induction on $m$. For $m=1$ the zeros of $g$ are
isolated, hence countable. Let $m\ge2$, and write $u=(u',s)$ with $u'\in\R^{m-1}$ and $s\in\R$.
For $k\ge0$, let $h_k(u'):=\partial_s^kg(u',0)$.
\begin{itemize}
\item Some $h_k$ is not identically zero. Otherwise, for each $u'$, all the Taylor coefficients
  at $0$ of the one-variable analytic function $g(u',\cdot)$ vanish, so $g(u',\cdot)\equiv0$;
  and then $g\equiv0$.
\item Fix such a $k$. The set of $u'$ for which $g(u',\cdot)\equiv0$ is contained in
  $\{h_k=0\}$, which has measure zero in $\R^{m-1}$ by the induction hypothesis.
\item For every other $u'$, the slice $\{s:\ g(u',s)=0\}$ is countable, and thus has measure zero
  in $\R$.
\end{itemize}
Fubini's theorem, applied to the indicator function of the closed set $\{g=0\}$, shows that
$\{g=0\}$ has measure zero.

Finally, $\{g=0\}$ is a semianalytic set, hence a countable union of embedded analytic
submanifolds \cite[Appendix~A]{S96}. None of them is open, since $\{g=0\}$ has empty interior,
so all of them have positive codimension. \qed

\end{document}